\documentclass[reprint,superscriptaddress,amsmath,amssymb,aps,prl]{revtex4-2}

\usepackage{graphicx}
\usepackage{dcolumn}
\usepackage{bm}
\usepackage{xcolor}
\usepackage[colorlinks=true,allcolors=blue]{hyperref}

\begin{document}

\title{Programmable temporal and spatiotemporal optical diffraction gratings}

\author{A. C. Harwood}
\email{a.harwood22@imperial.ac.uk}
\affiliation{Blackett Laboratory, Department of Physics, Imperial College London, London SW7 2AZ, UK}

\author{T. V. Raziman}
\affiliation{Blackett Laboratory, Department of Physics, Imperial College London, London SW7 2AZ, UK}
\affiliation{Department of Mathematics, Imperial College London, London, UK}

\author{I. Mukherjee}
\affiliation{Blackett Laboratory, Department of Physics, Imperial College London, London SW7 2AZ, UK}

\author{W. P. Wardley}
\affiliation{School of Physics and Astronomy, University of Exeter, Exeter EX4 4QL, UK}

\author{S. A. Maier}
\affiliation{Blackett Laboratory, Department of Physics, Imperial College London, London SW7 2AZ, UK}
\affiliation{School of Physics and Astronomy, Monash University, Clayton, VIC 3800, Australia}

\author{E. Hendry}
\affiliation{School of Physics and Astronomy, University of Exeter, Exeter EX4 4QL, UK}

\author{J. B. Pendry}
\affiliation{Blackett Laboratory, Department of Physics, Imperial College London, London SW7 2AZ, UK}

\author{S. Vezzoli}
\affiliation{Blackett Laboratory, Department of Physics, Imperial College London, London SW7 2AZ, UK}

\author{R. Sapienza}
\affiliation{Blackett Laboratory, Department of Physics, Imperial College London, London SW7 2AZ, UK}

\date{\today}

\begin{abstract}
Optical diffraction gratings redistribute light among discrete momentum states. Their temporal counterparts promise analogous control over frequency, but they require modulation that is strong, ultrafast and periodic, and have therefore remained inaccessible at optical frequencies. Here we realise temporal and spatiotemporal diffraction gratings with over 500\% reflectivity modulation by illuminating an indium tin oxide film with programmable trains of femtosecond pulses. The temporal gratings scatter light into discrete spectral orders with tunable spacings exceeding 2.5 THz, frequency shifts reaching 4.7 THz and first-order efficiencies of up to 1\%, while preserving the bandwidth of the input. By additionally structuring the modulation in space, we create synthetically moving gratings that diffract light into orders in both frequency and momentum, controlled through their period and synthetic velocity. These results establish a programmable optical interface for manipulating the frequency and momentum of light, opening a route towards photonic time crystals at optical frequencies.
\end{abstract}

\maketitle

\section*{Introduction} 

From refractive lenses to nanostructured metasurfaces, optical components control the momentum of light through the structure of matter in space~\cite{chenReviewMetasurfacesPhysics2016a}, but because they are static they conserve its frequency. Modulating a medium in time breaks time-translation symmetry, so that energy is no longer conserved and light can change frequency through time reflection~\cite{plansinisWhatTemporalAnalog2015} and refraction~\cite{mendoncaTimeRefractionTime2002}. Extending this to periodic modulation yields Floquet metamaterials~\cite{yinFloquetMetamaterials2022a}, temporal gratings and photonic time crystals (PTCs) whose momentum bandgaps amplify light~\cite{lustigPhotonicTimecrystalsFundamental2023}. However, high-contrast periodic modulation over timescales comparable to the wave period becomes increasingly difficult at higher frequencies, so photonic time~\cite{wangMetasurfacebasedRealizationPhotonic2023} and space-time~\cite{nasariObservationFloquetRotational2026} crystals, along with time reflection and related phenomena~\cite{moussaObservationTemporalReflection2023, jonesTimereflectionMicrowavesFast2024, galiffiBroadbandCoherentWave2023, ciabattoniObservationBroadbandSuperabsorption2025, zhengSpaceTimeMode2026}, have so far been realised mostly at microwave and radio frequencies.

Optically induced modulations of metasurfaces~\cite{shcherbakovUltrafastAllopticalTuning2017, karlFrequencyConversionTimevariant2020} and transparent conductive oxides (TCOs)~\cite{kinseyEpsilonnearzeroAldopedZnO2015, alamLargeOpticalNonlinearity2016} have brought time-varying media to optical frequencies through two broad classes of mechanism. Instantaneous, field-driven nonlinearities are inherently periodic and have enabled optical time reversal~\cite{vezzoliOpticalTimeReversal2018} and coherent perfect absorption~\cite{galiffiOpticalCoherentPerfect2026}, but are intrinsically weak~\cite{khurginFastSlowNonlinearities2021}, reaching near-unity modulation only for terahertz waves~\cite{guoPlasmonicMetamaterialTime2026}. Intensity-driven electronic modulations, by contrast, reach near-unity in TCOs~\cite{alamLargeOpticalNonlinearity2016, kinseyEpsilonnearzeroAldopedZnO2015} on slower, sub-picosecond timescales~\cite{harwoodCompetingAugerlikeIntraband2026}, underpinning time refraction~\cite{zhouBroadbandFrequencyTranslation2020, lustigTimerefractionOpticsSingle2023}, time diffraction~\cite{tiroleSaturableTimeVaryingMirror2022, tiroleDoubleslitTimeDiffraction2023} and, when structured in space, control over angle~\cite{hailUltrafastReconfigurableAlloptical2026} and over angle and frequency together~\cite{jaffraySpatiospectralOpticalFission2025, fanUltrafastWavefrontShaping2023a, harwoodSpacetimeOpticalDiffraction2025}. Extending these approaches to many-period modulations introduces further degrees of control, allowing the continuous scattering spectrum of an individual modulation to be structured into discrete diffraction orders whose spacing, linewidth and direction can be programmed.

\begin{figure*}
    \centering
    \includegraphics[width=\linewidth]{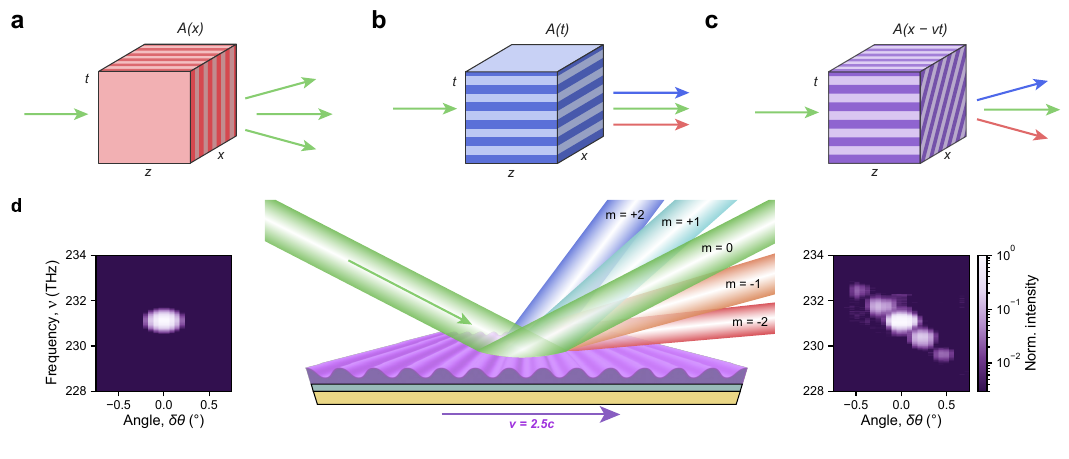}
    \caption{\textbf{Diffraction from periodically structured interfaces.} (a) A conventional spatial grating, periodic in one spatial dimension, scatters light into discrete orders in transverse momentum while conserving its frequency. (b) A temporal grating, homogeneous in space and periodic in time, conserves the transverse momentum of the scattered light while scattering it into discrete frequency orders. (c) A spatiotemporal grating is a spatially periodic modulation that moves synthetically with velocity $v$, which in turn defines a temporal period so that light is scattered into discrete orders in both transverse momentum and frequency. (d) Illustration of a spatiotemporal grating at near-infrared frequencies, which scatters an incident probe (input) into discrete, programmable orders in both frequency and momentum (output).}
    \label{fig:1}
\end{figure*}

Just as a spatial grating (Fig.~\ref{fig:1}a) diffracts light into discrete orders in momentum, a temporal grating (Fig.~\ref{fig:1}b) conserves momentum but diffracts light into discrete spectral orders spaced by the modulation rate, while setting a spatial grating in synthetic motion forms a spatiotemporal grating (Fig.~\ref{fig:1}c) that diffracts light in both momentum and frequency~\cite{deck-legerUniformvelocitySpacetimeCrystals2019, harwoodSpacetimeOpticalDiffraction2025}. Such gratings have attracted intense theoretical interest, as they drive transitions across the frequency-momentum plane that underpin synthetic dimensions~\cite{yuanSyntheticDimensionPhotonics2018a, duttSinglePhotonicCavity2020} and, when moving close to the speed of light, are predicted to amplify light without sub-cycle modulation~\cite{galiffiBroadbandNonreciprocalAmplification2019, mostafaBroadbandAmplificationLight2025}. Technologically, they would act as optical counterparts of electro-optic and acousto-optic modulators (Fig.~\ref{fig:1}d), steering light in both frequency and angle with shifts of terahertz rather than gigahertz or megahertz.

Here we demonstrate optical temporal and spatiotemporal gratings by pumping an ITO-Au bilayer with trains of up to ten pulses from a programmable space-time pulse shaper, each of which changes its reflectivity more than sixfold. With a spatially uniform pump, we first form a temporal grating that diffracts light into discrete, tunable spectral orders while retaining the probe bandwidth. By shaping the pulse train in space as well as time, we realise a grating that moves with programmable, transluminal synthetic velocity and diffracts light in both frequency and momentum, steered by its spatial period and velocity (Fig.~\ref{fig:1}c). Finally, we show how the finite response of ITO, through the shape of each modulation and its incomplete recovery between pulses, governs the efficiency and bandwidth of the gratings, charting a route towards all-optical frequency–momentum modulators and photonic time crystals at near-infrared frequencies.

\section*{Results}

\begin{figure*}
    \centering
    \includegraphics[width=\textwidth]{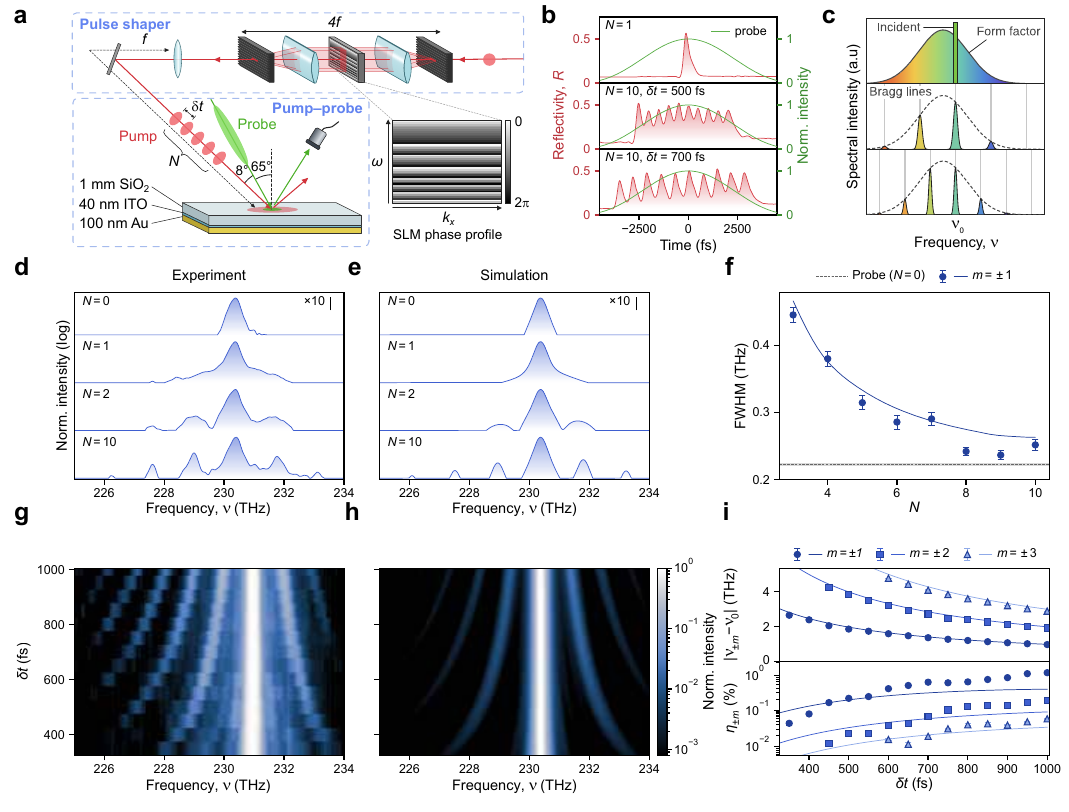}
    \caption{\textbf{Diffraction from temporal gratings.} (a) Experimental setup. A pulse shaper with a spatial light modulator (SLM) converts each pump pulse into a train of $N$ pulses separated by $\delta t$, which modulates an ITO-Au bilayer probed in reflection by a spectrally filtered, stretched probe. (b) Reflectivity modulation (red) for a single pump pulse ($N = 1$) and for trains of $N = 10$ pulses with $\delta t = 500$ and $700$\,fs, shown with the intensity envelope of the stretched probe (green). (c) Schematic of temporal diffraction: the form factor of a single modulation is sampled at Bragg lines spaced by $1/\delta t$, giving discrete orders about the probe frequency $\nu_0$. (d) Measured and (e) simulated reflected probe spectra for increasing $N$ at $\delta t = 700$\,fs, showing the emergence of discrete orders. (f) FWHM of the $m = \pm1$ orders as a function of $N$, converging towards the bandwidth of the unmodulated probe (dotted line). (g) Measured and (h) simulated reflected spectra as a function of $\delta t$ for $N = 5$. (i) Frequency shift $|\nu_m - \nu_0|$ (top) and diffraction efficiency $\eta_{\pm m}$ (bottom) of the $m = \pm1$, $\pm2$ and $\pm3$ orders as a function of $\delta t$. Lines in (f) and (i) are numerical simulations.}
    \label{fig:2}
\end{figure*}

Temporal modulation is achieved by pumping the sample with an intense sub-picosecond pulse and detecting the spectral changes in a weak, delayed probe pulse in a pump-probe configuration. Extending this to periodic modulation requires pump trains of programmable number and separation, which we generate with a programmable space-time pulse shaper (Fig.~\ref{fig:2}a), consisting of an SLM in the Fourier plane of a grating-based 4$f$ system, which imprints a phase pattern in ($k_x$, $\omega$) space~\cite{kondakciOpticalSpacetimeWave2019, yessenovSpacetimeWavePackets2022a, harwoodProgrammableSyntheticMotion2026}. The SLM pattern alone sets the number $N$ and separation $\delta t$ of near-equal amplitude (Supplementary Fig. 3), each of which reaches the sample at the same angle and with the same coupling efficiency, as we verify through spatially resolved cross-correlation (Supplementary Information).

Pulse trains of p-polarised, 160\,fs pulses centred at 231\,THz (1300\,nm) modulate a 40\,nm indium tin oxide (ITO) film ($\lambda_\mathrm{ENZ} = 1320$\,nm) situated between a 100\,nm gold layer and 1~mm SiO$_2$ substrate~\cite{tiroleSaturableTimeVaryingMirror2022} (Fig.~\ref{fig:2}a). The stack hosts a Berreman resonance that enhances the modulation, to which we couple by pumping at 73$^\circ$ and probing at 65$^\circ$, with degenerate pump and probe pulses. Each pump pulse heats the conduction electrons through intraband absorption, which increases their effective mass due to the non-parabolicity of the conduction band and thereby lowers the plasma frequency, which then recovers more slowly as the electrons cool~\cite{kinseyEpsilonnearzeroAldopedZnO2015, alamLargeOpticalNonlinearity2016, secondoAbsorptiveLossBand2020, harwoodCompetingAugerlikeIntraband2026}. The probe therefore experiences an ultrafast modulation of the complex reflection coefficient $r(t) = \rho(t)\,e^{i\phi(t)}$, with a rapid rise followed by a slower, few-hundred-femtosecond decay. Its depth is set by the fluence of each pulse, which we hold at 15\,mJcm$^{-2}$ in every configuration by scaling the total power of the train.

Figure~\ref{fig:2}b shows the modulation for a single pulse, with its fast rise and slow decay, and for ten-pulse trains with 500\,fs and 700\,fs periods, deconvolved from pump-probe traces taken with an unstretched probe. The SLM produces pulse trains of constant strength and period, without significant leading or trailing features. We filter the probe with a grating-based 4$f$ spectral filter to an approximately top-hat spectrum of 0.22\,THz bandwidth, lengthening it to $\sim$5\,ps so that it spans the full modulation pattern (Fig.~\ref{fig:2}b, green envelope). Because the train duration $N \delta t$ must fit within the $\sim$ 5 ps probe, and spacings $\delta t$ much below the $\sim$ 300 fs intraband recovery time cause successive modulations to merge, the trains are limited to around ten pulses (see Discussion). Moreover, a slower residual modulation from each pulse accumulates across the train and reduces the grating contrast (Supplementary Information).

\subsection*{Diffraction from temporal gratings}

The principle of diffraction from a temporal grating is illustrated in Fig.~\ref{fig:2}c. In the case of a single modulation, the reflected probe spectrum is the convolution of the incident probe spectrum with that of the modulation. For a train of $N$ identical modulations separated by $\delta t$, the modulation spectrum factorises, as for a spatial grating, into the form factor $F(\nu)$ of a single modulation and the structure factor $A_N(\nu)$ of the train (Methods). A single modulation of our sample scatters the probe into a broadened, red-shifted spectrum, owing to the asymmetric temporal profile of $\phi(t)$~\cite{tiroleSaturableTimeVaryingMirror2022}, while the structure factor confines the diffracted light to discrete orders at the spectral Bragg lines
\begin{equation}
    \nu_m = \nu_0 + \frac{m}{\delta t},
    \label{eq:bragg}
\end{equation}
where $m$ is the integer diffraction order.

Figs.~\ref{fig:2}d and e show the measured and simulated probe spectra as a function of $N$ for $\delta t = 700$\,fs at constant fluence per pulse. For $N=1$ we recover the red-shifted form factor of a single modulation~\cite{tiroleSaturableTimeVaryingMirror2022}, for $N=2$ the fringes of the temporal double slit~\cite{tiroleDoubleslitTimeDiffraction2023}, and for $N=10$ distinct, progressively weaker orders up to $m=\pm3$. As in a spatial grating, each additional period narrows the orders as $1/N$. However, once the grating becomes temporally broader than the probe, the width of each diffraction order converges to the probe bandwidth $\Delta\nu_\mathrm{p}$, as observed for $m=\pm1$ in Fig.~\ref{fig:2}f, which agrees closely with numerical simulations.

Tuning the second parameter of the train, $\delta t$, spreads the Bragg lines further apart across the fixed form factor and so controls the spacing of the orders. This is measured and simulated for $N=5$ in Figs.~\ref{fig:2}g and h, respectively, with $N$ chosen to keep all modulations within the duration of the probe. Since all five slits are then illuminated, at low $\delta t$ the diffracted spectrum also shows the $N-2=3$ faint secondary maxima characteristic of an $N$-slit grating. The frequency shift, taken as the mean magnitude of the positive and negative shifts of each order where both are present, scales as $m/\delta t$ as expected from Eq.~\eqref{eq:bragg}, with the first order exceeding 2.5\,THz at $\delta t = 350$\,fs (Fig.~\ref{fig:2}i, top). The diffraction efficiency $\eta_{\pm m}$, defined as the power in the $m$th order relative to the incident probe power, nevertheless falls as $\delta t$ decreases (Fig.~\ref{fig:2}i, bottom), even though more modulations then overlap with the peak of the probe. We attribute this to each pulse arriving before the preceding modulation has fully recovered, which reduces the grating contrast. Higher orders of a more widely spaced train therefore become the more efficient route to large shifts, matching the first-order efficiency at a shift of $\sim$2\,THz and exceeding it at larger shifts, while extending the accessible range to $\sim$4.7\,THz for $m=\pm3$.

\subsection*{Diffraction from spatiotemporal gratings}

\begin{figure*}
    \centering
    \includegraphics[width=\linewidth]{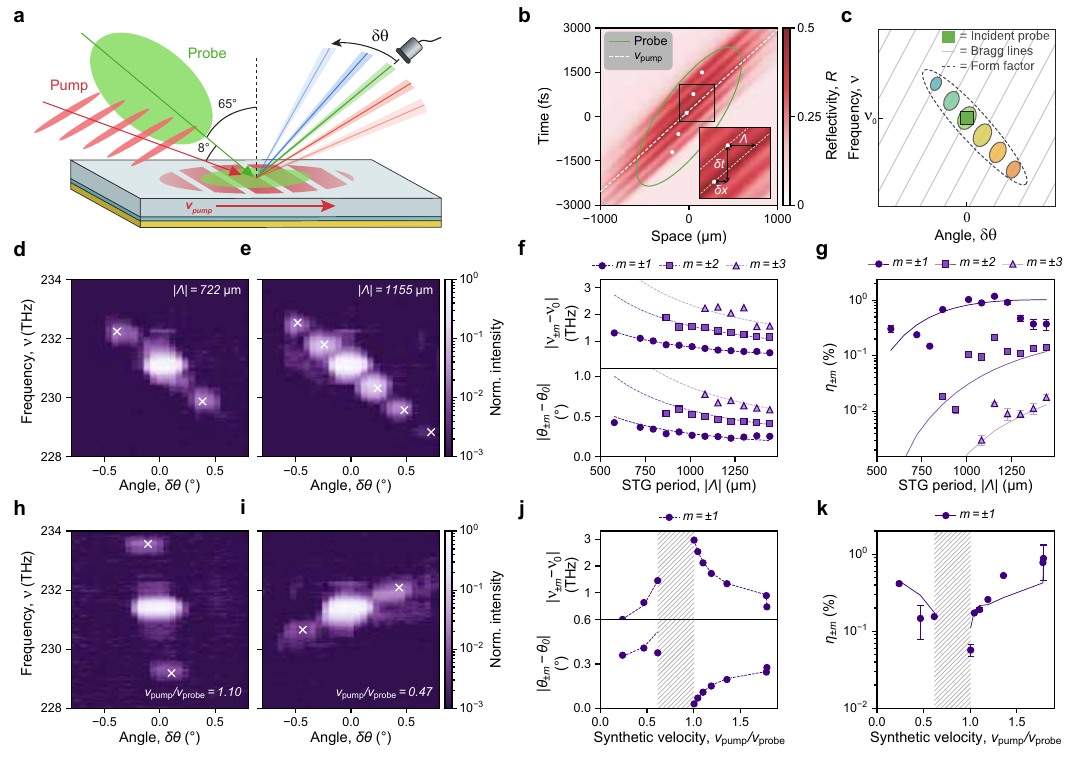}
    \caption{\textbf{Diffraction from spatiotemporal gratings.} (a) A train of pump pulses (red) with programmable pulse-front tilt and spatiotemporal separation writes a periodic modulation that moves synthetically across the ITO-Au bilayer at $v_\mathrm{pump}$, and the scattered probe (green) is resolved in angle and frequency. (b) Modelled reflectivity for pulses separated by $\delta x = $ 500\,\textmu m and $\delta t = $ 1810\,fs with $v_{pump}$ = 1.21c and the probe FWHM (green). (c) Schematic of spatiotemporal diffraction: the form factor of a single modulation (dashed) is sampled at Bragg lines, giving discrete orders about the incident probe (square). (d,e) Measured hyperspectral reflection for grating periods $\Lambda = 722$ and $1155$\,\textmu m at $v_\mathrm{pump}/v_\mathrm{probe} = $ 2.27, with analytical order positions (crosses). (f) Frequency (top) and angular (bottom) shifts and (g) efficiency of the $m = \pm1$, $\pm2$ and $\pm3$ orders as a function of $\Lambda$. (h,i) As (d,e) for $v_\mathrm{pump}/v_\mathrm{probe} = 1.10$ and $0.47$ at fixed $\delta x$ and $\delta t$. (j) Shifts and (k) efficiency of the $m = \pm1$ orders as a function of $v_\mathrm{pump}/v_\mathrm{probe}$, with no orders detectable in the hatched region. Dashed and solid lines in (f), (g), (j) and (k) are analytical and numerical predictions.}
    \label{fig:3}
\end{figure*}

A temporal grating conserves in-plane momentum, so it can shift the frequency of the scattered light but cannot steer it independently of that shift. To control both, we shape the pump in space as well as in time (Fig.~\ref{fig:3}a), stretching each pulse and giving it a pulse-front tilt so that it sweeps across the sample at a synthetic velocity $v_\mathrm{pump}$~\cite{harwoodSpacetimeOpticalDiffraction2025, harwoodProgrammableSyntheticMotion2026} and modulates a stripe in the $(x,t)$ plane whose slope is set by $v_\mathrm{pump}$. Offsetting successive pulses by a programmable $\delta x$ and $\delta t$ between their centres stacks these stripes into a grating moving at $v_\mathrm{pump}$, with spatial period $\Lambda = |\delta x - v_\mathrm{pump}\delta t|$ and temporal period $T = \Lambda/v_\mathrm{pump}$. With the pump and probe incident at 65$^\circ$ and 73$^\circ$ as before, we record the spectrum of the scattered probe as a function of $\delta\theta = \theta - \theta_0$, the angle in the plane of incidence measured from the specularly reflected direction $\theta_0$.

Figure~\ref{fig:3}b shows the modulation for $\delta x = 500~\mu$m, $\delta t = 1810$~fs and $v_\mathrm{pump} = 1.21c$, modelled from the space-time profile of the pump measured by spatially resolved cross-correlation, which we read out with a probe stretched to 3~ps and 400~$\mu$m FWHM in free space. Unlike the spatially homogeneous modulations above, this grating also imparts in-plane momentum, scattering light into orders in both transverse momentum and frequency satisfying
\begin{equation}
k_{x,m} = k_{x,0} + \frac{2\pi m}{\Lambda}, \qquad \nu_m = \nu_0 + \frac{m}{T}.
\label{eq:stbragg}
\end{equation}
Because $T$ is tied to $\Lambda$, these shifts are locked together by $v_\mathrm{pump}$, and in angle-frequency space the periodic stacking of modulations produces tilted Bragg lines (Fig.~\ref{fig:3}c), the two-dimensional counterpart of Fig.~\ref{fig:2}c. The form factor likewise becomes an ellipse elongated along a direction set by $v_\mathrm{pump}/v_\mathrm{probe}$~\cite{harwoodProgrammableSyntheticMotion2026}, and the orders appear where the Bragg lines cross it, spaced by an amount set by $\Lambda$ along a line of gradient
\begin{equation}
\frac{\delta\nu}{\delta\theta} = \frac{\nu_0\,\beta\cos\theta_0}{1 - \beta\sin\theta_0}, \qquad \beta = \frac{v_\mathrm{pump}}{c}.
\label{eq:gradient}
\end{equation}
Consequently, tuning $\Lambda$ and $v_\mathrm{pump}$ independently places the diffraction orders anywhere within the angle--frequency bandwidth of the modulation. Eq.~\eqref{eq:gradient} thus unifies diffraction from all three classes of grating, recovering the frequency-conserving spatial grating as $v_\mathrm{pump}\to 0$ and the momentum-conserving temporal grating as $v_\mathrm{pump}\to\infty$, while diverging at $v_\mathrm{pump} = v_\mathrm{probe} = c/\sin\theta_0$, where all orders lie at $\delta\theta = 0$ and are shifted in frequency only.

Figures~\ref{fig:3}d,e show measured hyperspectra, the reflected intensity as a function of angle and frequency, in which the undiffracted probe appears as a bright central spot and the diffracted orders as weaker satellites lying where the tilted Bragg lines of Fig.~\ref{fig:3}c cross the form factor. Increasing $\Lambda$ from 722 to 1155\,\textmu m at fixed $v_\mathrm{pump}$ packs these Bragg lines more closely, drawing the orders inwards along the gradient of Eq.~\eqref{eq:gradient}. As for the temporal grating, both the frequency (Fig.~\ref{fig:3}f, top) and angular (Fig.~\ref{fig:3}f, bottom) shifts therefore fall as $1/\Lambda$, in agreement with Eq.~\eqref{eq:stbragg} evaluated for the characterised pump trains, while their ratio remains constant. However, the coupled amplitude and phase dynamics of the complex reflection coefficient, which rises quickly and decays slowly, produce an asymmetric form factor centred away from the probe (Fig.~\ref{fig:3}c), preferentially enhancing the red-shifted orders. Meanwhile, the efficiency of the $m=\pm1$ orders rises towards $\sim$1\% with increasing period (Fig.~\ref{fig:3}g), with the higher orders following, since a longer period at fixed velocity allows each modulation to recover before the next arrives and so improves the grating contrast, as for the temporal grating.

Tuning $v_\mathrm{pump}$ at fixed $\delta x = 500$\,\textmu m and $\delta t = 1810$\,fs instead changes both elements of Fig.~\ref{fig:3}c, rotating the form factor according to Eq.~\eqref{eq:gradient} while changing $\Lambda$ and hence the Bragg-line spacing, so that the orders move along the form factor as it rotates (Fig.~\ref{fig:3}h--k). At $v_\mathrm{pump}/v_\mathrm{probe} = 1.10$, the form factor lies nearly parallel to the frequency axis, so the first orders are shifted by $\sim$2\,THz but deflected by only $\sim$0.1$^\circ$ (Fig.~\ref{fig:3}h), and the grating acts almost as a pure frequency shifter. At lower $v_\mathrm{pump}$, the form factor rotates past the frequency axis, so the order deflected to positive angles is up-shifted rather than down-shifted, reversing the correlation of Figs.~\ref{fig:3}d,e (Fig.~\ref{fig:3}i). Across the full range, the frequency shift rises as $\Lambda$ shrinks (Fig.~\ref{fig:3}j, top) and the angular shift passes through zero at the luminal point $v_\mathrm{pump} = v_\mathrm{probe}$ (Fig.~\ref{fig:3}j, bottom), both matching the analytical predictions for the characterised trains. For $0.65 \lesssim v_\mathrm{pump}/v_\mathrm{probe} < 1$ (hatched), however, $\Lambda$ shrinks further as $v_\mathrm{pump}$ approaches $\delta x/\delta t$, pushing the orders outside the form factor and below our detection limit, consistent with numerical simulations (Fig.~\ref{fig:3}k).

\section*{Discussion}

With first-order efficiencies of up to $\sim$1\% and shifts of up to $\sim$4.7\,THz, programmable in both angle and frequency, the gratings demonstrated here realise the terahertz counterparts of electro-optic and acousto-optic modulators, filling a gap between electro-optic devices, which preserve the bandwidth but shift light by less than $\sim$1\,THz~\cite{sislerElectricallyTunableSpace2024, zhuSpectralControlNonclassical2022}, and serrodyne and other nonlinear approaches, which reach several terahertz but reshape the spectrum and leave the shifted light collinear with the input~\cite{ballaUltrafastSerrodyneOptical2023}. The response of the medium defines the form factor of these gratings, setting the strength, asymmetry and rate of the orders, so that large shifts are reached most efficiently through higher orders of widely spaced trains and, with shorter pumps, would be bounded only by the intrinsic rise of ITO, which follows $\sim$10\,fs pulses~\cite{lustigTimerefractionOpticsSingle2023}, permitting shifts of tens of terahertz.

On the other hand, the intraband recovery limits the grating rate and contrast, and hence efficiency, at short periods, and its red-weighted form factor limits the achievable blueshift. Together with the $\sim$5\,ps probe, it also caps the temporal train at around ten pulses, since $N\delta t$ must fit within the probe while $\delta t$ must exceed the recovery time, although only the latter is intrinsic to the platform, as the probe could be lengthened by narrowing its bandwidth. A slower relaxation component~\cite{harwoodCompetingAugerlikeIntraband2026, guoLargeOpticalNonlinearity2016} further leaves a reflectivity offset that accumulates to $\sim$30\% after ten pulses (Supplementary Fig.~7) and, together with the damage threshold of TCO films~\cite{hayranokDispersion2022}, precluding continuous periodic modulation. Nevertheless, our numerical simulations (Figs.~\ref{fig:2} and~\ref{fig:3}), which neglect this offset, still closely reproduce the experimental results.

Furthermore, although these gratings do not constitute a photonic time crystal, they establish the periodic, programmable modulation that such crystals require~\cite{lustigPhotonicTimecrystalsFundamental2023}. Reaching the frequency condition of a PTC demands modulation approaching the optical cycle, which remains out of reach for near-infrared probes even with faster TCO relaxation mechanisms~\cite{harwoodCompetingAugerlikeIntraband2026}, but could be met at longer probe wavelengths~\cite{segalTimeObservationTime2026, hendryEffectsDueGeneration2025}. Spatiotemporal gratings instead replace this frequency condition with a velocity condition for amplification~\cite{galiffiBroadbandNonreciprocalAmplification2019, mostafaBroadbandAmplificationLight2025}, and those demonstrated here already tune through the corresponding luminal point, $v_\mathrm{pump} = v_\mathrm{probe}$, under programmable control. In either case, light must propagate within the modulated medium over many periods rather than reflect from a thin, absorbing film as it does here, which could be addressed by coupling the probe into plasmonic~\cite{razimanSurfacePlasmonPolariton2025} or waveguide modes~\cite{khurginPhotonicTimeCrystals2024b}.

To conclude, we have realised temporal and spatiotemporal diffraction gratings at near-infrared frequencies by modulating ITO with programmable trains of femtosecond pulses, which scatter light into discrete orders placed in angle and frequency by the period and velocity of the grating, with terahertz shifts and every parameter set by light alone. Beyond synthesising light in frequency and momentum, for example in synthetic frequency-momentum lattices~\cite{yuanSyntheticDimensionPhotonics2018a, duttSinglePhotonicCavity2020}, such gratings could couple light to surface waves~\cite{galiffiWoodAnomaliesSurfaceWave2020} and produce Cherenkov-like emission from superluminal motion~\cite{oueIfmmodeCheckCelseVCfierenkov2022}. Looking ahead, this work establishes a platform for realising photonic time and space-time crystals at optical frequencies, in which the periodic, programmable modulation demonstrated here is combined with faster material responses and light that propagates within the modulated medium.

\section*{Methods}
\subsection*{Pulse shaper}
Pulses centred at 231\,THz (1300\,nm) with a duration of 160\,fs are generated by an optical parametric amplifier (ORPHEUS, Light Conversion) pumped by a Yb:KGW laser (PHAROS, Light Conversion) at 100~Hz, and split into p-polarised pump and probe arms. The pump is structured by a space-time pulse shaper~\cite{harwoodProgrammableSyntheticMotion2026}, in which a grating (600\,lines/mm) and cylindrical lens ($f = 13$\,mm) disperse the pulse in frequency onto a phase-only spatial light modulator (Holoeye Pluto 2.1), while a final spherical lens ($f = 300$\,mm) Fourier-transforms the SLM plane onto the sample, so that the SLM addresses the joint $(k_x,\omega)$ spectrum of the pump. Trains of $N$ pulses separated by $\delta t$ are generated by Gerchberg--Saxton phase patterns along $\omega$, which are rotated in the $(k_x,\omega)$ plane to separate successive pulses in space and time and combined with a rotated cylindrical-lens phase that sets the pulse-front tilt, and hence $v_\mathrm{pump}$.

\subsection*{Pump-probe measurements}
The sample is a 40\,nm ITO film on a 1~mm SiO$_2$ cover slip, covered by 100\,nm of gold and illuminated through the glass, as in refs.~\cite{tiroleSaturableTimeVaryingMirror2022, harwoodProgrammableSyntheticMotion2026}. The pump is incident at $73^\circ$ with a fluence of approximately 15\,mJ\,cm$^{-2}$ per pulse, kept constant by scaling the total power of the train. The probe is incident at $65^\circ$ and, for the diffraction measurements, is filtered by a grating-based 4$f$ system to an approximately top-hat spectrum of 0.22\,THz, lengthening it to $\sim$5\,ps. However, for the space-time diffraction experiment, the probe is stretched in both space and time to 400\,\textmu m and $\sim$3\,ps. The reflected probe is collected by a lens ($f = 100$\,mm), and an aperture slit of 100 $\mu$m in its back focal plane selects the angle with a resolution of 0.06$^\circ$ before a fibre-coupled spectrometer (NIRvana, Princeton Instruments). Hyperspectral maps are recorded by translating the slit across the Fourier plane.

\subsection*{Pulse characterisation}
Each pump train is characterised by spatially resolved cross-correlation, using a reference pulse with 400$\mu$ m spatial FWHM and 160~fs temporal FWHM to sum-frequency in a 400\,\textmu m GaP wafer placed at the sample plane. The sample plane is imaged using a 2f-2f system, from which the space-time intensity of the SFG signal can be measured. Using the independently characterised duration and width of the reference pulse. from which the extent, $N$, $\delta t$, $\delta x$ $v_\mathrm{pump}$ are extracted after correcting for the angles of incidence of both beams.

\subsection*{Theory of temporal and spatiotemporal gratings}
For a deeply subwavelength film modulated slowly compared with an optical cycle, the reflected field is $E_\mathrm{r}(x,t) = r(x,t)\,E_\mathrm{in}(x,t)$, so that the reflected spectrum is the convolution of the probe spectrum with that of the modulation. For a train of identical, linearly superposed modulations displaced by $(\delta x, \delta t)$, $r(x,t) = r_0 + \sum_{n=0}^{N-1}\Delta r(x - n\delta x,\, t - n\delta t)$, whose Fourier transform factorises into the form factor $F(K,\Omega)$ of a single modulation and the structure factor
\begin{equation}
A_N(K,\Omega) = \sum_{n=0}^{N-1} e^{-in(K\delta x - \Omega\delta t)}.
\end{equation}
$|A_N|^2$ peaks on the Bragg lines $K\delta x - \Omega\delta t = 2\pi m$ with a width $\propto 1/N$. For a temporal grating ($\delta x = 0$) this gives the orders of Eq.~(1), weighted by $|F(\Omega_m)|^2$. For a spatiotemporal grating, each pulse writes a stripe $\Delta r = w(x)\,g(t - x/v_\mathrm{pump})$ whose form factor is concentrated along $\Omega = v_\mathrm{pump}K$, and the orders at its intersections with the Bragg lines give Eq.~(2), with $\Lambda = |\delta x - v_\mathrm{pump}\delta t|$ and $T = \Lambda/v_\mathrm{pump}$. Using $k_x = (\omega/c)\sin\theta$, the orders lie along a line in angle-frequency space with gradient according to Eq.~\ref{eq:gradient}~\cite{harwoodProgrammableSyntheticMotion2026}, which diverges at $v_\mathrm{pump} = v_\mathrm{probe} = c/\sin\theta_0$ and tends to the frequency-locked deflection of a purely temporal grating as $v_\mathrm{pump}\to\infty$. 

\subsection*{Numerical simulations}
The ITO is modelled as a Drude medium, $\varepsilon(\omega; x,t) = \varepsilon_\infty - \omega_\mathrm{p}^2(x,t)/[\omega(\omega + i\gamma)]$, with $\varepsilon_\infty = 3.9$, $\omega_\mathrm{p0}/2\pi = 450.5$\,THz and $\gamma = 130$\,rad~s$^{-1}$~\cite{harwoodProgrammableSyntheticMotion2026}. Each pump pulse lowers the plasma frequency, $\omega_\mathrm{p} = \omega_\mathrm{p0}[1 - \Delta\,f(x,t)]$, with $\Delta = 6.5\%$ obtained from single-pulse pump--probe measurements, where $f$ is a sum of phenomenological modulation events, one centered on each pulse of the measured train, each with a 30\,fs rise and a 300\,fs exponential decay~\cite{harwoodCompetingAugerlikeIntraband2026, liUltrafastSwitchingOptical2026}. Interband contributions, modulation of $\gamma$ and the slower lattice contribution are neglected in this low fluence regime. 

For spatiotemporal gratings, each event is additionally localised in space with the measured profile of the pump spot, with the offsets $\delta x$ and $\delta t$ between adjacent pulses, and hence the synthetic velocity $v_\mathrm{pump}$, taken from spatially resolved cross-correlation measurements of each pump train. The scattered field is computed using the measured probe spectrum and spot size as inputs, then mapped to angle and frequency through $k_x = (\omega/c)\sin\theta$ and convolved with the detection resolution. 

Simulated spectra and angular profiles for both the temporal and spatiotemporal gratings include the finite instrument resolution. To find the spectral resolution, we take the probe spectrum from the cross-correlation of the unpumped reflected probe, assuming a flat spectral phase, and fit the broadening needed to match the spectrometer measurement. We calibrate the angular resolution in the same way, using a probe spot of known size on the sample and therefore of known spatial-frequency bandwidth.

\subsection*{Author Contributions}
\noindent{Conceptualisation}: ACH, SV, RS.
Methodology: ACH, SV, TVR.
Software: ACH, IM, TVR.
Investigation: ACH, WPW, SV.
Visualisation: ACH, RS.
Writing - original draft:  ACH.
Writing - reviewing and editing: All authors contributed.
Supervision: RS, SV, TVR.

\subsection*{Acknowledgements}
A.C.H., T.V.R., W.P.W., E.H., J.B.P., S.V. and R.S. acknowledge support from the EPSRC via the META4D Programme Grant (EP/Y015673/1). A.C.H., S.V. and R.S. acknowledge funding from the European Research Council (ERC) under the European Union's Horizon Europe research and innovation programme (grant agreement No.~101201360, LUMINOUS). S.A.M. acknowledges the Lee-Lucas Chair in Physics. I.M. and T.V.R. thank the UK Metamaterials Network for the Summer Studentship.

\bibliographystyle{naturemag}
\bibliography{references}

@article{tiroleDoubleslitTimeDiffraction2023,
  volume = {19},
  title = {Double-slit time diffraction at optical frequencies},
  copyright = {2023 The Author(s), under exclusive licence to Springer Nature Limited},
  issn = {1745-2481},
  url = {https://www.nature.com/articles/s41567-023-01993-w},
  doi = {10.1038/s41567-023-01993-w},
  language = {en},
  urldate = {2023-04-13},
  journal = {Nature Physics},
  publisher = {Nature Publishing Group},
  author = {Tirole, Romain and Vezzoli, Stefano and Galiffi, Emanuele and Robertson, Iain and Maurice, Dries and Tilmann, Benjamin and Maier, Stefan A. and Pendry, John B. and Sapienza, Riccardo},
  month = apr,
  year = {2023},
  pages = {999--1002},
}

@article{harwoodSpacetimeOpticalDiffraction2025,
  title = {Space-time optical diffraction from synthetic motion},
  volume = {16},
  copyright = {2025 The Author(s)},
  issn = {2041-1723},
  url = {https://www.nature.com/articles/s41467-025-60159-9},
  doi = {10.1038/s41467-025-60159-9},
  language = {en},
  number = {1},
  urldate = {2025-06-06},
  journal = {Nature Communications},
  publisher = {Nature Publishing Group},
  author = {Harwood, A. C. and Vezzoli, S. and Raziman, T. V. and Hooper, C. and Tirole, R. and Wu, F. and Maier, S. A. and Pendry, J. B. and Horsley, S. a. R. and Sapienza, R.},
  month = jun,
  year = {2025},
  pages = {5147},
}

@article{galiffiOpticalCoherentPerfect2026,
  title = {Optical Coherent Perfect Absorption and Amplification in a Time-Varying Medium},
  author = {Galiffi, Emanuele and Harwood, Anthony C. and Vezzoli, Stefano and Tirole, Romain and Al{\`u}, Andrea and Sapienza, Riccardo},
  year = 2026,
  month = feb,
  journal = {Nature Photonics},
  volume = {20},
  number = {2},
  pages = {163--169},
  publisher = {Nature Publishing Group},
  issn = {1749-4893},
  doi = {10.1038/s41566-025-01833-8},
  urldate = {2026-12-15},
  copyright = {2026 The Author(s), under exclusive licence to Springer Nature Limited},
  langid = {english}
}

@article{yuanSyntheticDimensionPhotonics2018a,
  title = {Synthetic dimension in photonics},
  volume = {5},
  issn = {2334-2536},
  url = {https://opg.optica.org/abstract.cfm?URI=optica-5-11-1396},
  doi = {10.1364/OPTICA.5.001396},
  language = {en},
  number = {11},
  urldate = {2024-06-26},
  journal = {Optica},
  author = {Yuan, Luqi and Lin, Qian and Xiao, Meng and Fan, Shanhui},
  month = nov,
  year = {2018},
  pages = {1396},
}

@article{vezzoliOpticalTimeReversal2018,
  title = {Optical {Time} {Reversal} from {Time}-{Dependent} {Epsilon}-{Near}-{Zero} {Media}},
  volume = {120},
  url = {https://link.aps.org/doi/10.1103/PhysRevLett.120.043902},
  doi = {10.1103/PhysRevLett.120.043902},
  number = {4},
  urldate = {2023-03-02},
  journal = {Physical Review Letters},
  publisher = {American Physical Society},
  author = {Vezzoli, Stefano and Bruno, Vincenzo and DeVault, Clayton and Roger, Thomas and Shalaev, Vladimir M. and Boltasseva, Alexandra and Ferrera, Marcello and Clerici, Matteo and Dubietis, Audrius and Faccio, Daniele},
  month = jan,
  year = {2018},
  pages = {043902},
}

@article{guoPlasmonicMetamaterialTime2026,
  title = {Plasmonic metamaterial time crystal},
  volume = {656},
  copyright = {2026 The Author(s), under exclusive licence to Springer Nature Limited},
  issn = {1476-4687},
  url = {https://www.nature.com/articles/s41586-026-10825-9},
  doi = {10.1038/s41586-026-10825-9},
  language = {en},
  number = {8127},
  urldate = {2026-11-17},
  journal = {Nature},
  publisher = {Nature Publishing Group},
  author = {Guo, Tingwen and Sueiro, Jules and Andolina, Gian Marcello and Levchuk, Artem and Ponzoni, Stefano and Grasset, Romain and Monthe, Donald and Aupiais, Ian and Daineka, Dmitri and Briatico, Javier and de Oliveira, Thales VAG and Ponomaryov, Alexey and Arshad, Atiqa and Karimbana-Kandy, Arjun and Prajapati, Gulloo Lal and Ilyakov, Igor and Deinert, Jan-Christoph and Maehrlein, Sebastian F. and Perfetti, Luca and Schirò, Marco and Laplace, Yannis},
  month = aug,
  year = {2026},
  pages = {343--348},
}

@article{jaffraySpatiospectralOpticalFission2025,
  number = {6},
  volume = {19},
  title = {Spatio-spectral optical fission in time-varying subwavelength layers},
  copyright = {2025 The Author(s)},
  issn = {1749-4893},
  url = {https://www.nature.com/articles/s41566-025-01640-1},
  doi = {10.1038/s41566-025-01640-1},
  language = {en},
  urldate = {2025-04-28},
  journal = {Nature Photonics},
  publisher = {Nature Publishing Group},
  author = {Jaffray, Wallace and Stengel, Sven and Biancalana, Fabio and Fruhling, Colton Bradley and Ozlu, Mustafa and Scalora, Michael and Boltasseva, Alexandra and Shalaev, Vladimir M. and Ferrera, Marcello},
  month = mar,
  year = {2025},
  pages = {558--566},
}

@article{duttSinglePhotonicCavity2020,
  title = {A single photonic cavity with two independent physical synthetic dimensions},
  volume = {367},
  url = {https://www.science.org/doi/10.1126/science.aaz3071},
  doi = {10.1126/science.aaz3071},
  number = {6473},
  urldate = {2026-11-17},
  journal = {Science},
  publisher = {American Association for the Advancement of Science},
  author = {Dutt, Avik and Lin, Qian and Yuan, Luqi and Minkov, Momchil and Xiao, Meng and Fan, Shanhui},
  month = jan,
  year = {2020},
  pages = {59--64},
}

@article{galiffiWoodAnomaliesSurfaceWave2020,
  title = {Wood {Anomalies} and {Surface}-{Wave} {Excitation} with a {Time} {Grating}},
  volume = {125},
  url = {https://link.aps.org/doi/10.1103/PhysRevLett.125.127403},
  doi = {10.1103/PhysRevLett.125.127403},
  number = {12},
  urldate = {2026-11-17},
  journal = {Physical Review Letters},
  publisher = {American Physical Society},
  author = {Galiffi, Emanuele and Wang, Yao-Ting and Lim, Zhen and Pendry, J. B. and Alù, Andrea and Huidobro, Paloma A.},
  month = sep,
  year = {2020},
  pages = {127403},
}

@article{galiffiBroadbandNonreciprocalAmplification2019,
  doi = {10.1103/PhysRevLett.123.206101},
  title = {Broadband nonreciprocal amplification in luminal metamaterials},
  volume = {123},
  number = {20},
  journal = {Physical Review Letters},
  publisher = {APS},
  author = {Galiffi, E. and Huidobro, P. A. and Pendry, John B.},
  year = {2019},
  pages = {206101},
}

@article{nasariObservationFloquetRotational2026,
  title = {Observation of {Floquet} rotational super-radiance},
  volume = {655},
  copyright = {2026 The Author(s), under exclusive licence to Springer Nature Limited},
  issn = {1476-4687},
  url = {https://www.nature.com/articles/s41586-026-10725-y},
  doi = {10.1038/s41586-026-10725-y},
  language = {en},
  number = {8123},
  urldate = {2026-07-19},
  journal = {Nature},
  publisher = {Nature Publishing Group},
  author = {Nasari, Hadiseh and Moussa, Hady and Kasahara, Yoshiaki and Thielens, Arno and Alù, Andrea},
  month = jul,
  year = {2026},
  pages = {608--616},
}

@article{harwoodCompetingAugerlikeIntraband2026,
  title = {Competing {Auger}-like and intraband excitations drive anomalous modulations in indium tin oxide},
  volume = {13},
  issn = {2334-2536},
  url = {https://opg.optica.org/optica/abstract.cfm?uri=optica-13-10-1943},
  doi = {10.1364/OPTICA.607371},
  language = {EN},
  number = {10},
  urldate = {2026-11-03},
  journal = {Optica},
  publisher = {Optica Publishing Group},
  author = {Harwood, Anthony C. and Lim, Sean Z. J. and Raziman, T. V. and Li, Yan and Stones, Joseph and Tisch, John W. G. and Horsley, Simon A. R. and Vezzoli, Stefano and Pendry, John B. and Sapienza, Riccardo},
  month = oct,
  year = {2026},
  pages = {1943--1950},
}

@article{alamLargeOpticalNonlinearity2016,
  title = {Large optical nonlinearity of indium tin oxide in its epsilon-near-zero region},
  volume = {352},
  url = {https://www.science.org/doi/10.1126/science.aae0330},
  doi = {10.1126/science.aae0330},
  number = {6287},
  urldate = {2022-10-13},
  journal = {Science},
  publisher = {American Association for the Advancement of Science},
  author = {Alam, M. Zahirul and De Leon, Israel and Boyd, Robert W.},
  month = may,
  year = {2016},
  pages = {795--797},
}

@article{kinseyEpsilonnearzeroAldopedZnO2015,
  title = {Epsilon-near-zero {Al}-doped {ZnO} for ultrafast switching at telecom wavelengths},
  volume = {2},
  copyright = {© 2015 Optical Society of America},
  issn = {2334-2536},
  url = {https://opg.optica.org/optica/abstract.cfm?uri=optica-2-7-616},
  doi = {10.1364/OPTICA.2.000616},
  language = {EN},
  number = {7},
  urldate = {2023-05-21},
  journal = {Optica},
  publisher = {Optica Publishing Group},
  author = {Kinsey, N. and DeVault, C. and Kim, J. and Ferrera, M. and Shalaev, V. M. and Boltasseva, A.},
  month = jul,
  year = {2015},
  pages = {616--622},
}

@article{tiroleSaturableTimeVaryingMirror2022,
  title = {Saturable {Time}-{Varying} {Mirror} {Based} on an {Epsilon}-{Near}-{Zero} {Material}},
  volume = {18},
  url = {https://link.aps.org/doi/10.1103/PhysRevApplied.18.054067},
  doi = {10.1103/PhysRevApplied.18.054067},
  number = {5},
  urldate = {2024-04-11},
  journal = {Physical Review Applied},
  publisher = {American Physical Society},
  author = {Tirole, Romain and Galiffi, Emanuele and Dranczewski, Jakub and Attavar, Taran and Tilmann, Benjamin and Wang, Yao-Ting and Huidobro, Paloma A. and Alú, Andrea and Pendry, John B. and Maier, Stefan A. and Vezzoli, Stefano and Sapienza, Riccardo},
  month = nov,
  year = {2022},
  pages = {054067},
}

@article{yinFloquetMetamaterials2022a,
  title = {Floquet metamaterials},
  volume = {2},
  issn = {2662-8643},
  url = {https://doi.org/10.1186/s43593-022-00015-1},
  doi = {10.1186/s43593-022-00015-1},
  language = {en},
  number = {1},
  urldate = {2026-11-17},
  journal = {eLight},
  author = {Yin, Shixiong and Galiffi, Emanuele and Alù, Andrea},
  month = may,
  year = {2022},
  pages = {8},
}

@misc{harwoodProgrammableSyntheticMotion2026,
  title = {Programmable {Synthetic} {Motion} at a {Time}-{Varying} {Interface}},
  url = {http://arxiv.org/abs/2606.13557},
  doi = {10.48550/arXiv.2606.13557},
  urldate = {2026-06-23},
  publisher = {arXiv},
  author = {Harwood, A. C. and Cielecki, D. and Raziman, T. V. and Maier, S. A. and Vezzoli, S. and Sapienza, R.},
  month = jun,
  year = {2026},
  note = {arXiv:2606.13557 [physics.optics]},
}

@article{yessenovSpacetimeWavePackets2022a,
  title = {Space-time wave packets},
  volume = {14},
  copyright = {© 2022 Optica Publishing Group},
  issn = {1943-8206},
  url = {https://opg.optica.org/aop/abstract.cfm?uri=aop-14-3-455},
  doi = {10.1364/AOP.450016},
  language = {EN},
  number = {3},
  urldate = {2026-11-16},
  journal = {Advances in Optics and Photonics},
  publisher = {Optica Publishing Group},
  author = {Yessenov, Murat and Hall, Layton A. and Schepler, Kenneth L. and Abouraddy, Ayman F.},
  month = sep,
  year = {2022},
  pages = {455--570},
}

@article{chenReviewMetasurfacesPhysics2016a,
  title = {A review of metasurfaces: physics and applications},
  volume = {79},
  issn = {0034-4885},
  shorttitle = {A review of metasurfaces},
  url = {https://doi.org/10.1088/0034-4885/79/7/076401},
  doi = {10.1088/0034-4885/79/7/076401},
  language = {en},
  number = {7},
  urldate = {2026-06-04},
  journal = {Reports on Progress in Physics},
  publisher = {IOP Publishing},
  author = {Chen, Hou-Tong and Taylor, Antoinette J and Yu, Nanfang},
  month = jun,
  year = {2016},
  pages = {076401},
}

@misc{hendryEffectsDueGeneration2025,
  title = {Effects due to generation of negative frequencies during temporal diffraction},
  url = {http://arxiv.org/abs/2507.03491},
  doi = {10.48550/arXiv.2507.03491},
  urldate = {2026-05-10},
  publisher = {arXiv},
  author = {Hendry, E. and Hooper, C. M. and Wardley, W. P. and Horsley, S. A. R.},
  month = jul,
  year = {2025},
  note = {arXiv:2507.03491 [physics]},
}

@article{plansinisWhatTemporalAnalog2015,
  title = {What is the {Temporal} {Analog} of {Reflection} and {Refraction} of {Optical} {Beams}?},
  volume = {115},
  issn = {0031-9007, 1079-7114},
  url = {https://link.aps.org/doi/10.1103/PhysRevLett.115.183901},
  doi = {10.1103/PhysRevLett.115.183901},
  language = {en},
  number = {18},
  urldate = {2023-09-27},
  journal = {Physical Review Letters},
  author = {Plansinis, B. W. and Donaldson, W. R. and Agrawal, G. P.},
  month = oct,
  year = {2015},
  pages = {183901},
}

@article{galiffiBroadbandCoherentWave2023,
  number = {11},
  volume = {19},
  title = {Broadband coherent wave control through photonic collisions at time interfaces},
  copyright = {2023 The Author(s), under exclusive licence to Springer Nature Limited},
  issn = {1745-2481},
  url = {https://www.nature.com/articles/s41567-023-02165-6},
  doi = {10.1038/s41567-023-02165-6},
  language = {en},
  urldate = {2023-09-21},
  journal = {Nature Physics},
  publisher = {Nature Publishing Group},
  author = {Galiffi, Emanuele and Xu, Gengyu and Yin, Shixiong and Moussa, Hady and Ra’di, Younes and Alù, Andrea},
  month = aug,
  year = {2023},
  pages = {1703--1708},
}

@article{mendoncaTimeRefractionTime2002,
  title = {Time {Refraction} and {Time} {Reflection}: {Two} {Basic} {Concepts}},
  volume = {65},
  issn = {1402-4896},
  shorttitle = {Time {Refraction} and {Time} {Reflection}},
  url = {https://iopscience.iop.org/article/10.1238/Physica.Regular.065a00160/meta},
  doi = {10.1238/Physica.Regular.065a00160},
  language = {en},
  number = {2},
  urldate = {2023-09-22},
  journal = {Physica Scripta},
  publisher = {IOP Publishing},
  author = {Mendonça, J. T. and Shukla, P. K.},
  month = jan,
  year = {2002},
  pages = {160},
}

@article{lustigPhotonicTimecrystalsFundamental2023,
  title = {Photonic time-crystals - fundamental concepts [{Invited}]},
  volume = {31},
  copyright = {© 2023 Optica Publishing Group},
  issn = {1094-4087},
  url = {https://opg.optica.org/oe/abstract.cfm?uri=oe-31-6-9165},
  doi = {10.1364/OE.479367},
  language = {EN},
  number = {6},
  urldate = {2023-06-05},
  journal = {Optics Express},
  publisher = {Optica Publishing Group},
  author = {Lustig, Eran and Segal, Ohad and Saha, Soham and Fruhling, Colton and Shalaev, Vladimir M. and Boltasseva, Alexandra and Segev, Mordechai},
  month = mar,
  year = {2023},
  pages = {9165--9170},
}

@article{karlFrequencyConversionTimevariant2020,
  doi = {10.1021/acs.nanolett.0c02113},
  title = {Frequency conversion in a time-variant dielectric metasurface},
  volume = {20},
  number = {10},
  journal = {Nano Letters},
  publisher = {ACS Publications},
  author = {Karl, Nicholas and Vabishchevich, Polina P. and Shcherbakov, Maxim R. and Liu, Sheng and Sinclair, Michael B. and Shvets, Gennady and Brener, Igal},
  year = {2020},
  pages = {7052--7058},
}

@article{shcherbakovUltrafastAllopticalTuning2017,
  title = {Ultrafast all-optical tuning of direct-gap semiconductor metasurfaces},
  volume = {8},
  copyright = {2017 The Author(s)},
  issn = {2041-1723},
  url = {https://www.nature.com/articles/s41467-017-00019-3},
  doi = {10.1038/s41467-017-00019-3},
  language = {en},
  number = {1},
  urldate = {2026-06-08},
  journal = {Nature Communications},
  publisher = {Nature Publishing Group},
  author = {Shcherbakov, Maxim R. and Liu, Sheng and Zubyuk, Varvara V. and Vaskin, Aleksandr and Vabishchevich, Polina P. and Keeler, Gordon and Pertsch, Thomas and Dolgova, Tatyana V. and Staude, Isabelle and Brener, Igal and Fedyanin, Andrey A.},
  month = may,
  year = {2017},
  pages = {17},
}

@article{lustigTimerefractionOpticsSingle2023,
  title = {Time-refraction optics with single cycle modulation},
  volume = {12},
  copyright = {De Gruyter expressly reserves the right to use all content for commercial text and data mining within the meaning of Section 44b of the German Copyright Act.},
  issn = {2192-8614},
  url = {https://www.degruyter.com/document/doi/10.1515/nanoph-2023-0126/html?lang=en},
  doi = {10.1515/nanoph-2023-0126},
  language = {en},
  number = {12},
  urldate = {2023-08-22},
  journal = {Nanophotonics},
  publisher = {De Gruyter},
  author = {Lustig, Eran and Segal, Ohad and Saha, Soham and Bordo, Eliyahu and Chowdhury, Sarah N. and Sharabi, Yonatan and Fleischer, Avner and Boltasseva, Alexandra and Cohen, Oren and Shalaev, Vladimir M. and Segev, Mordechai},
  month = jun,
  year = {2023},
  pages = {2221--2230},
}

@article{zhouBroadbandFrequencyTranslation2020,
  title = {Broadband frequency translation through time refraction in an epsilon-near-zero material},
  volume = {11},
  copyright = {2020 The Author(s)},
  issn = {2041-1723},
  url = {https://www.nature.com/articles/s41467-020-15682-2},
  doi = {10.1038/s41467-020-15682-2},
  language = {en},
  number = {1},
  urldate = {2024-10-24},
  journal = {Nature Communications},
  publisher = {Nature Publishing Group},
  author = {Zhou, Yiyu and Alam, M. Zahirul and Karimi, Mohammad and Upham, Jeremy and Reshef, Orad and Liu, Cong and Willner, Alan E. and Boyd, Robert W.},
  month = may,
  year = {2020},
  pages = {2180},
}

@article{moussaObservationTemporalReflection2023,
  title = {Observation of temporal reflection and broadband frequency translation at photonic time interfaces},
  volume = {19},
  copyright = {2023 The Author(s), under exclusive licence to Springer Nature Limited},
  issn = {1745-2481},
  url = {https://www.nature.com/articles/s41567-023-01975-y},
  doi = {10.1038/s41567-023-01975-y},
  language = {en},
  number = {6},
  urldate = {2023-09-20},
  journal = {Nature Physics},
  publisher = {Nature Publishing Group},
  author = {Moussa, Hady and Xu, Gengyu and Yin, Shixiong and Galiffi, Emanuele and Ra’di, Younes and Alù, Andrea},
  month = jun,
  year = {2023},
  pages = {863--868},
}

@article{jonesTimereflectionMicrowavesFast2024,
  title = {Time-reflection of microwaves by a fast optically-controlled time-boundary},
  volume = {15},
  copyright = {2024 The Author(s)},
  issn = {2041-1723},
  url = {https://www.nature.com/articles/s41467-024-51171-6},
  doi = {10.1038/s41467-024-51171-6},
  language = {en},
  number = {1},
  urldate = {2026-06-18},
  journal = {Nature Communications},
  publisher = {Nature Publishing Group},
  author = {Jones, Thomas R. and Kildishev, Alexander V. and Segev, Mordechai and Peroulis, Dimitrios},
  month = aug,
  year = {2024},
  pages = {6786},
}

@article{khurginFastSlowNonlinearities2021,
  title = {Fast and {Slow} {Nonlinearities} in {Epsilon}‐{Near}‐{Zero} {Materials}},
  volume = {15},
  issn = {1863-8880, 1863-8899},
  url = {https://onlinelibrary.wiley.com/doi/10.1002/lpor.202000291},
  doi = {10.1002/lpor.202000291},
  language = {en},
  number = {2},
  urldate = {2024-01-09},
  journal = {Laser \& Photonics Reviews},
  author = {Khurgin, Jacob B. and Clerici, Matteo and Kinsey, Nathaniel},
  month = feb,
  year = {2021},
  pages = {2000291},
}

@article{hayranokDispersion2022,
  title = {$\hbar\omega$ versus $\hbar k$: dispersion and energy constraints on time-varying photonic materials and time crystals [{Invited}]},
  volume = {12},
  issn = {2159-3930},
  shorttitle = {$\hbar\omega$ versus $\hbar k$},
  url = {https://opg.optica.org/abstract.cfm?URI=ome-12-10-3904},
  doi = {10.1364/OME.471672},
  language = {en},
  number = {10},
  urldate = {2024-01-12},
  journal = {Optical Materials Express},
  author = {Hayran, Zeki and Khurgin, Jacob B. and Monticone, Francesco},
  month = oct,
  year = {2022},
  pages = {3904},
}

@article{ciabattoniObservationBroadbandSuperabsorption2025,
  title = {Observation of Broadband Super-Absorption of Electromagnetic Waves through Space-Time Symmetry Breaking},
  author = {Ciabattoni, Matteo and Hayran, Zeki and Monticone, Francesco},
  year = 2025,
  month = jan,
  journal = {Science Advances},
  volume = {11},
  number = {3},
  pages = {eads7407},
  publisher = {American Association for the Advancement of Science},
  doi = {10.1126/sciadv.ads7407},
  urldate = {2026-12-04}
}

@article{oueIfmmodeCheckCelseVCfierenkov2022,
  title = {{\v{C}}erenkov radiation in vacuum from a superluminal grating},
  volume = {4},
  url = {https://link.aps.org/doi/10.1103/PhysRevResearch.4.013064},
  doi = {10.1103/PhysRevResearch.4.013064},
  number = {1},
  urldate = {2023-10-11},
  journal = {Physical Review Research},
  publisher = {American Physical Society},
  author = {Oue, Daigo and Ding, Kun and Pendry, J. B.},
  month = jan,
  year = {2022},
  pages = {013064},
}

@article{wangMetasurfacebasedRealizationPhotonic2023,
  title = {Metasurface-based realization of photonic time crystals},
  volume = {9},
  url = {https://www.science.org/doi/10.1126/sciadv.adg7541},
  doi = {10.1126/sciadv.adg7541},
  number = {14},
  urldate = {2026-07-27},
  journal = {Science Advances},
  publisher = {American Association for the Advancement of Science},
  author = {Wang, Xuchen and Mirmoosa, Mohammad Sajjad and Asadchy, Viktar S. and Rockstuhl, Carsten and Fan, Shanhui and Tretyakov, Sergei A.},
  month = apr,
  year = {2023},
  pages = {eadg7541},
}

@article{liUltrafastSwitchingOptical2026,
  title = {Ultrafast switching of optical properties in a doped semiconductor by intense femtosecond laser pulses},
  volume = {15},
  copyright = {2026 The Author(s)},
  issn = {2047-7538},
  url = {https://www.nature.com/articles/s41377-026-02346-x},
  doi = {10.1038/s41377-026-02346-x},
  language = {en},
  number = {1},
  urldate = {2026-08-06},
  journal = {Light: Science \& Applications},
  publisher = {Nature Publishing Group},
  author = {Li, Yan and Vezzoli, Stefano and Klee, Tim and Broughton, Joseph J. and Tirole, Romain and Harwood, Anthony C. and Allegre, Hortense and Horsley, Simon A. R. and Sapienza, Riccardo and Pendry, John B. and Tisch, John W. G.},
  month = aug,
  year = {2026},
  pages = {336},
}

@article{kondakciOpticalSpacetimeWave2019,
  title = {Optical space-time wave packets having arbitrary group velocities in free space},
  volume = {10},
  copyright = {2019 The Author(s)},
  issn = {2041-1723},
  url = {https://www.nature.com/articles/s41467-019-08735-8},
  doi = {10.1038/s41467-019-08735-8},
  language = {en},
  number = {1},
  urldate = {2026-05-18},
  journal = {Nature Communications},
  publisher = {Nature Publishing Group},
  author = {Kondakci, H. Esat and Abouraddy, Ayman F.},
  month = feb,
  year = {2019},
  pages = {929},
}

@article{deck-legerUniformvelocitySpacetimeCrystals2019,
  title = {Uniform-velocity spacetime crystals},
  volume = {1},
  issn = {2577-5421, 2577-5421},
  url = {https://www.spiedigitallibrary.org/journals/advanced-photonics/volume-1/issue-5/056002/Uniform-velocity-spacetime-crystals/10.1117/1.AP.1.5.056002.full},
  doi = {10.1117/1.AP.1.5.056002},
  number = {5},
  urldate = {2024-10-24},
  journal = {Advanced Photonics},
  publisher = {SPIE},
  author = {Deck-Léger, Zoé-Lise and Chamanara, Nima and Skorobogatiy, Maksim and Silveirinha, Mário G. and Caloz, Christophe},
  month = oct,
  year = {2019},
  pages = {056002},
}

@article{secondoAbsorptiveLossBand2020,
  title = {Absorptive loss and band non-parabolicity as a physical origin of large nonlinearity in epsilon-near-zero materials},
  volume = {10},
  copyright = {© 2020 Optical Society of America},
  issn = {2159-3930},
  url = {https://opg.optica.org/ome/abstract.cfm?uri=ome-10-7-1545},
  doi = {10.1364/OME.394111},
  language = {EN},
  number = {7},
  urldate = {2024-10-25},
  journal = {Optical Materials Express},
  publisher = {Optica Publishing Group},
  author = {Secondo, Ray and Khurgin, Jacob and Kinsey, Nathaniel},
  month = jul,
  year = {2020},
  pages = {1545--1560},
}

@article{guoLargeOpticalNonlinearity2016,
  title = {Large optical nonlinearity of {ITO} nanorods for sub-picosecond all-optical modulation of the full-visible spectrum},
  volume = {7},
  copyright = {2016 The Author(s)},
  issn = {2041-1723},
  url = {https://www.nature.com/articles/ncomms12892},
  doi = {10.1038/ncomms12892},
  language = {en},
  number = {1},
  urldate = {2023-05-22},
  journal = {Nature Communications},
  publisher = {Nature Publishing Group},
  author = {Guo, Peijun and Schaller, Richard D. and Ocola, Leonidas E. and Diroll, Benjamin T. and Ketterson, John B. and Chang, Robert P. H.},
  month = sep,
  year = {2016},
  pages = {12892},
}

@article{ballaUltrafastSerrodyneOptical2023,
  title = {Ultrafast serrodyne optical frequency translator},
  volume = {17},
  copyright = {2022 The Author(s)},
  issn = {1749-4893},
  url = {https://www.nature.com/articles/s41566-022-01121-9},
  doi = {10.1038/s41566-022-01121-9},
  language = {en},
  number = {2},
  urldate = {2026-11-23},
  journal = {Nature Photonics},
  publisher = {Nature Publishing Group},
  author = {Balla, Prannay and Tünnermann, Henrik and Salman, Sarper H. and Fan, Mingqi and Alisauskas, Skirmantas and Hartl, Ingmar and Heyl, Christoph M.},
  month = feb,
  year = {2023},
  pages = {187--192},
}

@article{sislerElectricallyTunableSpace2024,
  number = {10},
  volume = {19},
  title = {Electrically tunable space–time metasurfaces at optical frequencies},
  copyright = {2024 The Author(s), under exclusive licence to Springer Nature Limited},
  issn = {1748-3395},
  url = {https://www.nature.com/articles/s41565-024-01728-9},
  doi = {10.1038/s41565-024-01728-9},
  language = {en},
  urldate = {2024-07-25},
  journal = {Nature Nanotechnology},
  publisher = {Nature Publishing Group},
  author = {Sisler, Jared and Thureja, Prachi and Grajower, Meir Y. and Sokhoyan, Ruzan and Huang, Ivy and Atwater, Harry A.},
  month = jul,
  year = {2024},
  pages = {1491--1498},
}

@article{zhuSpectralControlNonclassical2022,
  title = {Spectral control of nonclassical light pulses using an integrated thin-film lithium niobate modulator},
  volume = {11},
  copyright = {2022 The Author(s)},
  issn = {2047-7538},
  url = {https://www.nature.com/articles/s41377-022-01029-7},
  doi = {10.1038/s41377-022-01029-7},
  language = {en},
  number = {1},
  urldate = {2026-11-24},
  journal = {Light: Science \& Applications},
  publisher = {Nature Publishing Group},
  author = {Zhu, Di and Chen, Changchen and Yu, Mengjie and Shao, Linbo and Hu, Yaowen and Xin, C. J. and Yeh, Matthew and Ghosh, Soumya and He, Lingyan and Reimer, Christian and Sinclair, Neil and Wong, Franco N. C. and Zhang, Mian and Lončar, Marko},
  month = nov,
  year = {2022},
  pages = {327},
}

@article{hailUltrafastReconfigurableAlloptical2026,
  title = {Ultrafast, reconfigurable all-optical beam steering and spatial light modulation},
  volume = {21},
  copyright = {2026 The Author(s), under exclusive licence to Springer Nature Limited},
  issn = {1748-3395},
  url = {https://www.nature.com/articles/s41565-026-02199-w},
  doi = {10.1038/s41565-026-02199-w},
  language = {en},
  number = {7},
  urldate = {2026-11-24},
  journal = {Nature Nanotechnology},
  publisher = {Nature Publishing Group},
  author = {Hail, Claudio U. and Michaeli, Lior and Atwater, Harry A.},
  month = jul,
  year = {2026},
  pages = {940--947},
}

@misc{mostafaBroadbandAmplificationLight2025,
  title = {Broadband amplification of light through adiabatic spatiotemporal modulation},
  url = {http://arxiv.org/abs/2506.20358},
  doi = {10.48550/arXiv.2506.20358},
  urldate = {2026-11-20},
  publisher = {arXiv},
  author = {Mostafa, M. H. and Mirmoosa, M. S. and Galiffi, E. and Yin, S. and Alù, A. and Tretyakov, S. A.},
  month = jun,
  year = {2025},
  note = {arXiv:2506.20358 [physics.optics]},
}

@article{fanUltrafastWavefrontShaping2023a,
  title = {Ultrafast {Wavefront} {Shaping} via {Space}-{Time} {Refraction}},
  volume = {10},
  url = {https://doi.org/10.1021/acsphotonics.3c00498},
  doi = {10.1021/acsphotonics.3c00498},
  number = {8},
  urldate = {2024-04-18},
  journal = {ACS Photonics},
  publisher = {American Chemical Society},
  author = {Fan, Qingyuan and Shaltout, Amr M. and van de Groep, Jorik and Brongersma, Mark L. and Lindenberg, Aaron M.},
  month = aug,
  year = {2023},
  pages = {2467--2473},
}

@misc{razimanSurfacePlasmonPolariton2025,
  title = {Surface {Plasmon} {Polariton} {Excitation} in {Time}-modulated {Media}},
  url = {http://arxiv.org/abs/2507.05126},
  doi = {10.48550/arXiv.2507.05126},
  urldate = {2026-05-18},
  publisher = {arXiv},
  author = {Raziman, T. V. and Touboul, Marie and Sapienza, Riccardo and Craster, Richard V. and Rodríguez-Fortuño, Francisco J.},
  month = jul,
  year = {2025},
  note = {arXiv:2507.05126 [physics.optics]},
}

@article{khurginPhotonicTimeCrystals2024b,
  title = {Photonic {Time} {Crystals} and {Parametric} {Amplification}: {Similarity} and {Distinction}},
  volume = {11},
  copyright = {https://doi.org/10.15223/policy-029},
  issn = {2330-4022, 2330-4022},
  shorttitle = {Photonic {Time} {Crystals} and {Parametric} {Amplification}},
  url = {https://pubs.acs.org/doi/10.1021/acsphotonics.4c00607},
  doi = {10.1021/acsphotonics.4c00607},
  language = {en},
  number = {6},
  urldate = {2026-05-18},
  journal = {ACS Photonics},
  author = {Khurgin, Jacob B.},
  month = jun,
  year = {2024},
  pages = {2150--2159},
}

@article{segalTimeObservationTime2026,
  title = {About time: {Observation} of time reflection at optical frequencies},
  volume = {0},
  shorttitle = {About time},
  url = {https://www.science.org/doi/10.1126/science.aek6411},
  doi = {10.1126/science.aek6411},
  number = {0},
  urldate = {2026-12-04},
  journal = {Science},
  publisher = {American Association for the Advancement of Science},
  author = {Segal, Ohad and Konforty, Noa and Schiller, Oded and Tolchin, Maxwell J. and Yasniger, Tony and Birk, Michael and Palatnik, Alexander and Saha, Soham and Sidorenko, Pavel and Maria, Jon-Paul and Plotnik, Yonatan and Segev, Mordechai},
  month = dec,
  year = {2026},
  pages = {eaek6411},
}

@article{zhengSpaceTimeMode2026,
  title = {Space–time–mode-coding metasurfaces for full-space wave control},
  copyright = {2026 The Author(s), under exclusive licence to Springer Nature Limited},
  issn = {2520-1131},
  url = {https://www.nature.com/articles/s41928-026-01740-y},
  doi = {10.1038/s41928-026-01740-y},
  language = {en},
  urldate = {2026-12-16},
  journal = {Nature Electronics},
  publisher = {Nature Publishing Group},
  author = {Zheng, Yi Ning and Zhang, Lei and Chen, Xiao Qing and Verde, Francesco and Shi, Hao Tian and He, Shi and Liu, Shuo and Cheng, Qiang and Galdi, Vincenzo and Cui, Tie Jun},
  month = dec,
  year = {2026},
  pages = {1--13},
}

\end{document}